\documentclass[conference,10pt]{IEEEtran}
\IEEEoverridecommandlockouts

\usepackage[T1]{fontenc}
\usepackage{lmodern}
\usepackage{amsmath,amssymb}
\usepackage{booktabs}
\usepackage{array}
\usepackage{cite}
\usepackage{url}
\usepackage{microtype}
\usepackage{xcolor}
\definecolor{gigaBlue}{HTML}{235EA7}
\definecolor{gigaOrange}{HTML}{CD651B}
\definecolor{gigaTeal}{HTML}{137F76}
\definecolor{gigaBlueTint}{HTML}{EDF4FD}
\definecolor{gigaTealTint}{HTML}{EFF9F7}
\usepackage[hidelinks]{hyperref}

\begin{document}

\title{Cache Prefetching for ML-Relevant DSP Kernels:\\A Trace-Driven Characterization}
\author{\IEEEauthorblockN{Tushar Dhananjay Kale\textsuperscript{1,*}, Prathamesh Kanchan Redkar\textsuperscript{2,*}, Soma N. Ghosh\textsuperscript{1}, Metkar Shilpa P\textsuperscript{2}}
\IEEEauthorblockA{\textsuperscript{1}Department of Computer Science and Engineering, COEP Technological University, Pune, India\\
\texttt{kaletd25.comp@coeptech.ac.in}, \texttt{gsn.comp@coeptech.ac.in}}
\IEEEauthorblockA{\textsuperscript{2}Department of Electronics and Telecommunication, COEP Technological University, Pune, India\\
\texttt{redkarpk25.extc@coeptech.ac.in}, \texttt{metkars.extc@coeptech.ac.in}}
\thanks{\textsuperscript{*}Tushar Dhananjay Kale and Prathamesh Kanchan Redkar contributed equally to this work.}}
\maketitle

\begin{abstract}
Similar prefetching performance need not require similar prefetch activity in CPU-executed computational kernels relevant to machine learning (ML). In a fixed, trace-driven matrix-multiplication pilot, L1D IPCP and Berti achieve 0.99799 and 0.99678 instructions per cycle (IPC), respectively---a difference of approximately 0.12\%---while Berti generates 60.11\% fewer L1D prefetch requests. Their useful-to-filled prefetch ratios are 75.39\% and 99.78\%, respectively; both improve IPC by approximately 47\% over no prefetching. On convolution, Berti achieves a 10.89\% IPC gain versus IPCP's 10.80\%, with 98.88\% fewer L1D prefetch requests. We contextualize this observation with 13 frozen digital-signal-processing (DSP) instruction traces containing exactly 1,274,683,876 dynamic records and 52 position-stratified characterization windows. Full-trace adjacent source-address same-line fractions range from 29.34\% to 70.72\%. A separate, prospectively specified pilot completes 12 matched runs for FFT, convolution, and matrix multiplication under four configurations. The results motivate joint examination of locality, cache-miss behavior, and prefetch activity. They are single-attempt results from one Athena-derived CPU-style simulator, not demonstrations of energy savings or end-to-end ML inference acceleration.
\end{abstract}


\section{Introduction}
Machine-learning systems depend on more than arithmetic throughput. Dense linear transforms and convolutions appear directly in neural-network operators, whereas Fourier transforms and audio features can support sensing or preprocessing stages around inference. CPU execution paths can therefore encounter distinct memory-access patterns even when the computations serve the same broad application. Deployment-oriented MLPerf studies \cite{mlperf,mlperftiny} and embedded inference libraries such as CMSIS-NN \cite{cmsisnn} emphasize the importance of efficient computational primitives; MCUNet \cite{mcunet} demonstrates the significance of memory-aware inference on constrained devices. These are motivations for studying memory behavior, not evidence that our trace-driven experiments reproduce those systems.

Hardware prefetching attempts to hide memory latency by fetching data before a demand access. IPCP predicts instruction-pointer-correlated patterns \cite{ipcp}, Berti selects local deltas \cite{berti}, and Pythia investigates feedback-guided prefetching \cite{pythia}. A useful prediction must arrive at a helpful cache level and at an appropriate time; additional activity may also consume queues or cache capacity. Consequently, measuring IPC alone can obscure important distinctions between prefetcher configurations.

Our central observation is a particularly clear example. In matrix multiplication, L1D IPCP and Berti obtain almost identical IPC (0.99799 versus 0.99678), but Berti generates 60.11\% fewer L1D prefetch requests and records a much higher useful-to-filled ratio. On convolution, the two L1D treatments also achieve nearly equal IPC gains, despite Berti generating 98.88\% fewer requests; FFT exhibits a different response. We therefore study an exploratory, trace-grounded question: \emph{how do DSP-kernel address characteristics, cache response, and prefetch activity vary together under controlled prefetching treatments?}

The larger evidence base is a frozen 13-kernel collection; its descriptive characterization is separate from the prospectively selected four-kernel pilot, of which three kernels have complete matched simulation results. We make three contributions:
\begin{itemize}
\item \textbf{Trace-based characterization.} We analyze 1.275 billion dynamic instruction records across 13 DSP traces, including address composition, adjacent same-line locality, hotspot-sensitive reuse, and position-dependent footprint.
\item \textbf{Matched prefetcher evaluation.} We report 12 completed single-core, fixed-window simulations for FFT, convolution, and matrix multiplication across four explicitly identified treatments and preserve the unsuccessful MFCC baseline outcome.
\item \textbf{Performance--activity trade-offs.} We quantify cases in which similar IPC accompanies substantially different L1D prefetch-request, fill, and useful-line counts, with explicit cache-level and counter-semantics boundaries.
\end{itemize}

The study supplies evidence for further ML-relevant CPU memory-system research; it does not introduce a new prefetcher, infer energy reduction from request counts, or measure the latency of a deployed neural network.

\section{ML Workloads and Related Research}
\subsection{Computational primitives and deployed applications}
MLPerf Inference and MLPerf Tiny address end-to-end inference in their respective deployment contexts \cite{mlperf,mlperftiny}. Tango supplies neural-network workloads for architectural evaluation \cite{tango}; DeepBench deliberately examines operators such as convolution and matrix multiplication \cite{deepbench}. CMSIS-NN provides optimized neural-network kernels for Arm Cortex-M CPUs \cite{cmsisnn}, and MCUNet combines architecture and inference-engine design for microcontrollers \cite{mcunet}. Our approach differs: a controlled CPU-style trace simulation isolates a single computation's cache and prefetch events. \emph{Functional relevance} to an ML operator does not imply identical implementation, input dimensions, data types, or deployed performance.

The pilot covers matrix multiplication (dense linear transformations), convolution (convolutional operators), FFT (spectral processing), and MFCC (audio feature extraction). MFCC is characterized in the corpus but lacks completed prefetcher comparisons. The traces were not generated by, nor calibrated against, the cited inference frameworks.

\subsection{Locality and prefetching research}
Eyeriss illustrates how data reuse and movement shape accelerator design \cite{eyeriss}, but accelerator-level energy results cannot be transferred to our CPU-style simulation. IPCP, Berti, and Pythia demonstrate different ways to derive and exploit future access predictions \cite{ipcp,berti,pythia}; Micro-MAMA studies multicore coordination between prefetching agents \cite{micromama}. In the upstream Athena revision associated with this study, \texttt{scooby.cc} implements the Pythia-family reinforcement-learning prefetcher. Our L2C runs identify the module as Scooby, load \texttt{pythia.ini}, enable featurewise SARSA learning, and log nonzero training events. The configured LLC-fill override and placement distinguish this treatment from the L1D arms and from the original published Pythia evaluation.

Benchmark suites including Rodinia, MiBench, and BEEBS motivate algorithmically diverse, documented workload collections \cite{rodinia,mibench,beebs}. SPEC CPU2017 characterization \cite{specchar} and temporal analysis \cite{specmem} provide methodological points of comparison; SimPoint demonstrates the importance of execution-phase selection \cite{simpoint}. Here we do not claim statistically established differences from SPEC, a result that requires a future matched external-suite comparison.

\section{Trace Corpus and Measurement Protocol}
\subsection{Accepted corpus and evidence layers}
The corpus spans transforms (FFT, DCT, DWT, STFT), filtering (FIR, IIR, LMS, polyphase, AEC/NLMS), convolution, matrix multiplication, beamforming, and MFCC extraction. Table~\ref{tab:corpus} records all 13 accepted trace lengths. These are \emph{dynamic instruction records}, not counts of loads or memory references.

\begin{table}[t]
\caption{Frozen DSP instruction-trace cohort. Counts are dynamic instruction records.}
\label{tab:corpus}
\centering\footnotesize
\setlength{\tabcolsep}{3.4pt}
\begin{tabular}{lr@{\hspace{0.8em}}lr}
\toprule
Kernel & Records & Kernel & Records\\
\midrule
FFT & 69,607,705 & CONV & 65,426,935\\
MatMul & 101,321,253 & MFCC & 114,614,807\\
FIR & 68,105,642 & IIR & 62,390,447\\
DCT & 63,009,469 & DWT & 64,254,895\\
LMS & 64,722,031 & Polyphase & 69,065,955\\
STFT & 80,714,506 & Beamform & 346,893,926\\
AEC/NLMS & 104,556,305 & & \\
\midrule
\multicolumn{4}{c}{\textbf{Total: 1,274,683,876 records across 13 traces}}\\
\bottomrule
\end{tabular}
\end{table}

\begin{figure}[t]
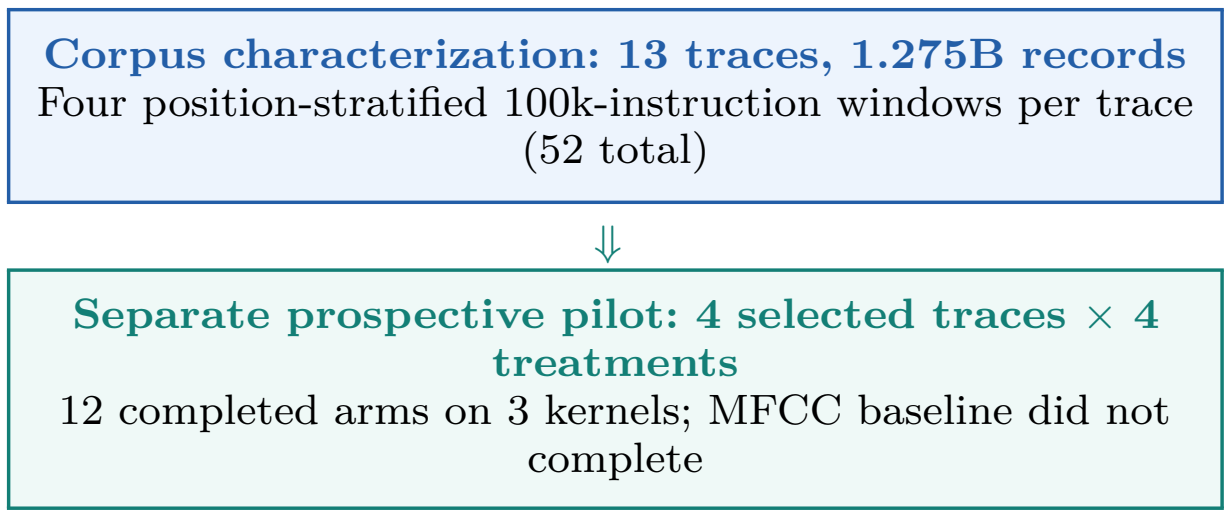

\centering
\setlength{\fboxsep}{5pt}
\setlength{\fboxrule}{0.65pt}
\begin{minipage}{0.96\columnwidth}
\centering\footnotesize
\fcolorbox{gigaBlue}{gigaBlueTint}{\parbox{0.90\columnwidth}{\centering\textbf{\textcolor{gigaBlue}{Corpus characterization: 13 traces, 1.275B records}}\\Four position-stratified 100k-instruction windows per trace (52 total)}}\\[4pt]
{\color{gigaTeal}\(\Downarrow\)} \smallskip\\[-2pt]
\fcolorbox{gigaTeal}{gigaTealTint}{\parbox{0.90\columnwidth}{\centering\textbf{\textcolor{gigaTeal}{Separate prospective pilot: 4 selected traces $\times$ 4 treatments}}\\12 completed arms on 3 kernels; MFCC baseline did not complete}}
\end{minipage}
\caption{Distinct descriptive and simulation evidence layers. Characterization of 13 traces is not a 13-kernel prefetcher evaluation.}
\label{fig:layers}
\end{figure}

Every accepted Athena/ChampSim-style record is 64 bytes and encodes an instruction pointer, branch information, at most two destination-address slots, and at most four source-address slots. We count a slot as an address reference only if nonzero and map address $a$ to nominal 64-byte line $\ell(a)=\lfloor a/64\rfloor$. The format does not encode access widths or the within-instruction ordering of several memory operations. Address proximity is therefore not a measured cache hit or a proof of prefetchability.

\subsection{Full-trace scans and sampled windows}
For every full trace, we count branch-marked dynamic instructions, nonzero source/destination address slots, and consecutive source-address pairs belonging to the same nominal line. We also analyze four nonoverlapping 100,000-instruction windows starting near 0\%, 25\%, 50\%, and 75\% of each trace. These 52 windows cover 5.2 million sampled records; their descriptive statistics do not replace the full-trace scans over 1.275 billion records. Source/destination slots are flattened in a fixed destination-then-source order for sampled measurements; this is a counting convention rather than recovered execution ordering.

For each sampled window we count unique 64-byte lines, the fraction of address references to a line seen among the preceding 1,024 references ($R_{1024}$), and the fraction represented by the ten most frequent lines (Hot10). We remove those ten lines, rebuild the address sequence, and recompute $R_{1024}^{-10}$. Each reported window statistic is an unweighted mean over four positions, not a replicate-based population estimate. An independent scalar decoder cross-checked unique-line counts in all 52 windows.

\subsection{Integrity, input provenance, and public artifacts}
All 13 compressed trace files passed 64-byte record-alignment screening. Four selected pilot streams additionally passed complete XZ-stream integrity and SHA-256 identity checks. The fixed simulator executable, settings, trace identifiers, and one-shot launch manifest were recorded before the prospective campaign. Successful pilot logs were audited for normal termination, prefetcher initialization, expected instruction retirement, IPC arithmetic, and absence of trace-replay warnings. A valid record count alone cannot exclude internal deadlock or read-ahead behavior.

We provide the 13 compressed traces, workload sources, SHA-256 manifests, scripts, and characterization data in the public repository.\footnote{Public artifact: \texttt{https://github.com/PrathameshREDKAR/}\\
\texttt{Embedded-AI-DSP-TraceSuite-Research}. The separate prospective logs and publication hash inventory are under \texttt{prospective\_pilot\_2026/}.} The separate \texttt{prospective\_pilot\_2026/} export contains 12 successful logs, the MFCC failure log, attempt markers, and an inventory of original and publication SHA-256 hashes. It is distinct from the historical five-workload results. The public release does not include the executed simulator binary or a project-wide reuse license.

\begin{table}[t]
\caption{Problem instances specified by the released C++ workload sources. Compilation provenance is documented separately in the frozen checkpoints.}
\label{tab:inputs}
\centering\footnotesize
\setlength{\tabcolsep}{3pt}
\begin{tabular}{@{}lp{0.70\columnwidth}@{}}
\toprule
Kernel & Released source parameters\\
\midrule
FFT & 100 separate 1,024-point complex, double-precision radix-2 transforms; synthetic tone input.\\
Convolution & Three 256$\times$256 double-precision inputs, direct 3$\times$3 convolution, 254$\times$254 output.\\
MatMul & Two executions of 128$\times$128 double-precision matrix multiplication.\\
MFCC & Two executions using 16,384 audio samples, 100 frames, a 512-point FFT, and 26 mel filters.\\
\bottomrule
\end{tabular}
\end{table}
Table~\ref{tab:inputs} documents deterministic synthetic source-level inputs, not end-to-end inference tensors. Frozen acceptance records document MSVC \texttt{/Od} (optimizations disabled) for the FFT, convolution, and MatMul workloads. The currently retained FFT and MatMul executables match the SHA-256 hashes in their respective acceptance records. The convolution acceptance record documents \texttt{/Od}, but provides no executable hash for that comparison. These checks do not establish compiler flags for the other ten traces or complete source-to-trace provenance.

\section{Workload Memory Characterization}
\subsection{Source composition and line adjacency}
Let $N_s$ and $N_d$ be counts of nonzero source- and destination-address slots. Source share is $100N_s/(N_s+N_d)$, \emph{not} the fraction of instructions that execute loads. For consecutive recorded nonzero source addresses $a_1,\ldots,a_m$, define
\begin{equation}
\label{eq:same}
S_{64}=\frac{1}{m-1}\sum_{i=2}^{m}\mathbf{1}\!\left[\left\lfloor\frac{a_i}{64}\right\rfloor=\left\lfloor\frac{a_{i-1}}{64}\right\rfloor\right].
\end{equation}
The 64-byte unit is a nominal grouping, not the recorded access size. Table~\ref{tab:char} distinguishes full-trace source share, branch fraction, and $S_{64}$ from sampled Hot10 and $R_{1024}$ statistics.

\begin{table}[t]
\caption{Thirteen-trace characterization (\%). Src., Br., and Same are full-trace statistics; Hot10, Raw, and Filtered are means of four windows. Filtered denotes $R_{1024}^{-10}$.}
\label{tab:char}
\centering\scriptsize
\setlength{\tabcolsep}{2.8pt}
\begin{tabular}{lrrrrrr}
\toprule
Workload & Src. & Br. & Same & Hot10 & Raw & Filtered\\
\midrule
FFT &75.0&6.0&70.7&95.3&99.2&85.0\\
Convolution &81.6&10.1&53.2&94.1&99.7&94.7\\
MatMul &81.7&8.4&55.6&86.4&89.7&89.5\\
MFCC &67.9&3.2&55.1&80.8&98.8&94.6\\
STFT &63.8&5.8&59.4&75.7&99.4&98.0\\
FIR &81.4&10.2&55.7&90.7&99.9&99.4\\
IIR &66.7&11.8&37.5&83.4&97.9&87.5\\
DCT &81.2&8.5&29.3&91.7&99.5&96.9\\
DWT &78.0&8.2&66.5&78.0&97.2&87.5\\
LMS &81.2&10.8&38.9&88.1&99.7&99.6\\
Polyphase &76.8&15.5&64.6&94.6&99.9&98.9\\
Beamforming &67.3&18.2&48.7&96.3&99.7&93.1\\
AEC/NLMS &77.7&8.1&52.3&86.9&98.0&99.5\\
\bottomrule
\end{tabular}
\end{table}

Across full traces, $S_{64}$ ranges from 29.34\% (DCT) to 70.72\% (FFT), a 41.38-percentage-point spread; branch-marked instruction fractions range from 3.21\% (MFCC) to 18.16\% (beamforming). Among simulation-complete kernels, FFT has 70.72\% adjacent source same-line references, versus 53.23\% for convolution and 55.61\% for MatMul. These are address-stream properties rather than L1 hit rates.

\subsection{Hot lines and bounded reuse}
FFT's Hot10 fraction averages 95.27\%. Its sampled recent-reference reuse falls from 99.17\% to 85.03\% after excluding the ten hottest lines (14.14 percentage points). Corresponding changes include declines of 10.43 points for IIR, 9.73 for DWT, and 4.90 for convolution. MatMul changes by only approximately 0.21 points (89.70\% to 89.48\%), and AEC/NLMS \emph{increases} by 1.57 points. Removing references changes both the sequence and the bounded history, so the statistic is a sensitivity analysis, not an independent estimate of miss probability.

\subsection{Position-dependent address footprints}
\begin{table}[t]
\caption{Distinct nominal 64-byte lines in four 100k-instruction windows. These are sampled reference footprints, not whole-program working sets.}
\label{tab:foot}
\centering\footnotesize
\setlength{\tabcolsep}{3.6pt}
\begin{tabular}{lrrrrr}
\toprule
Kernel & 0\% & 25\% & 50\% & 75\% & Max/min\\
\midrule
FFT&263&263&263&263&1.00\\
Convolution&145&144&144&144&1.01\\
MatMul&665&664&665&664&1.00\\
STFT&156&86&90&169&1.97\\
MFCC&1,257&144&1,257&144&8.73\\
\bottomrule
\end{tabular}
\end{table}

Table~\ref{tab:foot} shows MFCC varying by $8.73\times$ between sampled positions, STFT by $1.97\times$, but FFT and MatMul remaining nearly stable. Small line counts within a sampling interval may reflect concentrated or repeatedly executed working sets; they do not establish overall application problem dimensions or cache residency. Neither can the MFCC variation be assigned to named computational phases without stage labels. These contrasts motivate cache-level measurement rather than an assumption that a single locality scalar predicts prefetcher benefit.

\section{Simulation Methodology}
\subsection{Fixed CPU-style modeling environment}
We use a fixed, Athena-derived ChampSim executable \cite{athena,champsim} to simulate a single-core CPU-style hierarchy, not an edge-SoC-calibrated system. The released ROI logs print the actual cache geometry, pipeline settings, and memory parameters summarized in Table~\ref{tab:arch}. All matched arms use 10 million warm-up instructions and 50 million measured instructions, LLC LRU replacement, and a configured DDR4-3200 data rate. Simulator seeds are identical across treatments \emph{within} each kernel (FFT: 1297; convolution: 2099; MatMul: 1538).

\begin{table}[t]
\caption{Executed single-core simulation settings printed in the released ROI logs. Cache capacities are KiB; latencies are cycles.}
\label{tab:arch}
\centering\footnotesize
\setlength{\tabcolsep}{3.3pt}
\begin{tabular}{@{}p{0.32\columnwidth}p{0.59\columnwidth}@{}}
\toprule
Parameter & As-run value \\
\midrule
Processor & 4.0 GHz; fetch/decode/retire width 6; 512-entry ROB \\
L1 instruction cache & 32 KiB; 8-way; 4-cycle latency \\
L1 data cache & 48 KiB; 12-way; 5-cycle latency; 16 MSHRs \\
L2 cache (L2C) & 1,280 KiB; 20-way; 10-cycle latency; 48 MSHRs \\
Last-level cache (LLC) & 3,072 KiB; 12-way; 40-cycle latency; 64 MSHRs \\
Cache line & 64 bytes \\
Replacement / DRAM & LLC LRU; DDR4-3200; one DRAM channel \\
Warm-up / ROI & 10M / 50M retired instructions \\
Treatments & No prefetch; IPCP/Berti at L1D; Pythia/Scooby at L2C with LLC-fill override \\
\bottomrule
\end{tabular}
\end{table}

\subsection{Treatments and attempted matrix}
\begin{table}[t]
\caption{Four precommitted treatments. Scooby/L2C differs in placement \emph{and} mechanism from the L1D configurations.}
\label{tab:treat}
\centering\footnotesize\setlength{\tabcolsep}{2pt}
\begin{tabular}{@{}lp{0.39\columnwidth}p{0.26\columnwidth}@{}}
\toprule
Label & Mechanism & \shortstack[l]{Placement/\\configuration}\\
\midrule
NOPREF & Disabled & \texttt{nopref.ini}\\
IPCP & Instruction-pointer classifier & L1D\\
Berti & Local-delta prefetcher & L1D\\
Pythia/Scooby & Featurewise SARSA & L2C; LLC fill\\
\bottomrule
\end{tabular}
\end{table}

The fourth treatment selects Pythia/Scooby at L2C using \texttt{pythia.ini} with \texttt{l2c\_prefetcher\_force\_prefetch\_at\_llc=true}, which directs its prefetch fills to LLC. As-run logs identify featurewise SARSA training and show nonzero training calls (22,127 on FFT, 22,280 on convolution, and 369,875 on MatMul). We distinguish (A) the same-level IPCP--Berti comparison at L1D from (B) the separately placed Pythia/Scooby configuration. This is not an algorithm-only or placement-only ablation, nor a claim to reproduce the evaluation in the original Pythia paper.

Four prospective kernels (FFT, convolution, MatMul, and MFCC) crossed with four treatments give 16 planned arms. The first three kernels each completed all four arms, for \emph{exactly 12} matched results. MFCC--NOPREF deadlocked before completing warm-up; the remaining three MFCC treatments were not launched under the prespecified stop rule. Nine of the other corpus traces were not selected for this pilot. The successful runs retired 50,000,000--50,000,002 measurement-region instructions per arm.

\subsection{Performance and activity metrics}
For workload $w$ and treatment $p$, let $I_{w,p}$ be ROI retired instructions and $C_{w,p}$ ROI cycles. We report
\begin{equation}
\label{eq:ipc}
\mathrm{IPC}_{w,p}=\frac{I_{w,p}}{C_{w,p}},\quad
G_{w,p}=100\left(\frac{\mathrm{IPC}_{w,p}}{\mathrm{IPC}_{w,0}}-1\right),
\end{equation}
where $0$ denotes NOPREF. With $W=\{\text{FFT, CONV, MATMUL}\}$, the descriptive geometric mean of matched IPC ratios is
\begin{equation}
\label{eq:gm}
\mathrm{GM}_p=\left(\prod_{w\in W}\frac{\mathrm{IPC}_{w,p}}{\mathrm{IPC}_{w,0}}\right)^{1/3}.
\end{equation}
A reported ``GM gain'' is $100(\mathrm{GM}_p-1)$ percent. L1D demand-load MPKI is the count of \emph{demand-load} misses divided by ROI retired instructions, times 1,000. Prefetch requests are \texttt{prefetch\_line()} invocations in the inspected source; issuance follows successful queue submission; fills count prefetch-marked blocks installed in cache. ``Useful'' counts a block first accessed while its prefetch flag remains set, and ``useless'' is recorded when such an unused block is replaced by a later fill. The descriptive ratio $U/F$ is useful divided by filled within the ROI; it is neither epoch-smoothed feedback accuracy nor a direct measurement of DRAM traffic or energy.

We evaluated each configured arm once, with a four-hour time limit and fixed trace/executable identifiers. We retained the failed MFCC attempt, applied the prespecified stop rule, and introduced no replacement results. We checked successful logs for normal completion, correct retirement, and IPC/counter arithmetic. No independent workload/input replications, confidence intervals, or hardware energy measurements are available.

\section{Results and Architectural Insights}
\subsection{Prefetching response depends on kernel}
\begin{figure}[t]
\centering\scriptsize
\setlength{\tabcolsep}{2.45pt}
\newcommand{\barIPCP}[1]{\textcolor{gigaBlue}{\rule{#1cm}{5pt}}}
\newcommand{\barBerti}[1]{\textcolor{gigaOrange}{\rule{#1cm}{5pt}}}
\newcommand{\barScooby}[1]{\textcolor{gigaTeal}{\rule{#1cm}{5pt}}}
\begin{minipage}{0.99\columnwidth}
\textbf{(a) FFT and convolution}\hfill\emph{IPC-gain bars: linear 0--12\%}\\[-1pt]
\begin{tabular}{@{}llrrl@{}}
\toprule
Kernel & Treatment & Gain (\%) & Req./k & Gain bar\\
\midrule
FFT & IPCP (L1D) & 1.11 & 39.57 & \barIPCP{0.167}\\
 & Berti (L1D) & 3.28 & 0.22 & \barBerti{0.492}\\
 & Scooby (L2C) & 3.88 & --- & \barScooby{0.582}\\[1pt]
Convolution & IPCP (L1D) & 10.80 & 33.10 & \barIPCP{1.620}\\
 & Berti (L1D) & 10.89 & 0.37 & \barBerti{1.634}\\
 & Scooby (L2C) & 6.06 & --- & \barScooby{0.909}\\
\bottomrule
\end{tabular}\\[5pt]
\textbf{(b) Matrix multiplication}\hfill\emph{IPC-gain bars: linear 0--50\%}\\[-1pt]
\begin{tabular}{@{}llrrl@{}}
\toprule
Kernel & Treatment & Gain (\%) & Req./k & Gain bar\\
\midrule
MatMul & IPCP (L1D) & 47.03 & 88.52 & \barIPCP{1.693}\\
 & Berti (L1D) & 46.86 & 35.31 & \barBerti{1.687}\\
 & Scooby (L2C) & 0.21 & --- & \barScooby{0.013}\\
\bottomrule
\end{tabular}
\end{minipage}
\caption{\emph{Two-metric view} of the single-attempt pilot: IPC gain over the matched no-prefetch baseline and L1D prefetch requests per 1,000 ROI instructions (Req./k). Request intensity applies to the L1D IPCP/Berti pair; ``---'' excludes the separately placed L2C Scooby treatment from that same-level metric. Bars encode \emph{only} IPC gain, with distinct labeled linear scales across panels. Blue = IPCP, orange = Berti, teal = Pythia/Scooby. Request counts do not measure DRAM traffic or energy. No independent input replications were performed.}
\label{fig:gain}
\end{figure}

NOPREF IPCs are 1.58631 (FFT), 1.57119 (convolution), and 0.67875 (MatMul). Figure~\ref{fig:gain} reports gains of 1.11\%, 3.28\%, and 3.88\% on FFT for IPCP, Berti, and Scooby/L2C; 10.80\%, 10.89\%, and 6.06\% on convolution; and 47.03\%, 46.86\%, and 0.21\% on MatMul. The corresponding descriptive GM gains across the three completed kernels are 18.10\%, 18.92\%, and 3.36\%. These are results for fixed configurations and selected traces, not a ranking across the distribution of ML workloads.

\subsection{Demand misses and the cache-level boundary}
\begin{table}[t]
\caption{L1D \emph{demand-load} MPKI in the 50M-instruction ROI. Pythia/Scooby at L2C has the same \emph{observed} values as NOPREF in these runs; omitted to avoid duplication.}
\label{tab:mpki}
\centering\footnotesize
\setlength{\tabcolsep}{3.3pt}
\begin{tabular}{lrrr}
\toprule
Kernel & NOPREF & IPCP & Berti\\
\midrule
FFT &0.369&0.281&0.208\\
Convolution &0.375&0.010&0.006\\
MatMul &41.785&10.703&11.054\\
\bottomrule
\end{tabular}
\end{table}

MatMul starts at 41.785 L1D demand-load MPKI, versus less than 0.38 for FFT and convolution (Table~\ref{tab:mpki}). IPCP and Berti reduce MatMul demand-load misses by 74.39\% and 73.55\%, consistent with their large IPC gains. Comparing MatMul NOPREF with IPCP, 23,564,555 fewer ROI cycles accompany 1,554,113 fewer L1D demand-load misses: a descriptive quotient of 15.16 cycles per fewer miss. This cross-configuration ratio is \emph{not} an isolated per-miss latency penalty or a causal partition of saved cycles.

For convolution, the public ROI logs record 18,764 baseline demand-load misses versus 520 (IPCP) and 300 (Berti), giving reductions of 97.23\% and 98.40\% from unrounded counts. These reductions do not translate into proportional IPC gains; Table~\ref{tab:mpki} rounds MPKI to three decimals. Table~\ref{tab:convcounts} also reports RFO and prefetch miss counts, which demand-load MPKI excludes.

Pythia/Scooby records the same \emph{observed} L1D demand-load MPKI as NOPREF in all three kernels, but issues L2C-generated requests (63,711 on FFT, 64,579 on convolution, 1,043,515 on MatMul) configured to fill at LLC. Mean L1D miss latency falls from 175.34 to 100.74 cycles on FFT and from 163.88 to 114.92 cycles on convolution. For convolution, demand-load misses (18,764), RFO misses (18,489), and total L1D misses (37,253) are \emph{unchanged} from NOPREF to Pythia/Scooby, while ROI cycles fall from 31,823,103 to 30,003,820. The reported average latency is not a causal cycle decomposition; RFO service and overlapping stalls cannot be apportioned using these aggregate counters. Total L1D misses also include prefetch misses under L1D prefetching. On MatMul, NOPREF has 2,089,253 L1D demand-load misses but only 3,275 L2C total misses. These observations suggest hierarchy-sensitive behavior without isolating cache placement from prediction mechanism.

\begin{table}[t]
\caption{Convolution ROI L1D miss counts from released logs. \emph{Total} includes prefetch misses; it is not a demand-only miss count. RFO = read-for-ownership.}
\label{tab:convcounts}
\centering\footnotesize\setlength{\tabcolsep}{3.4pt}
\begin{tabular}{@{}lrrrr@{}}
\toprule
Treatment & Load & RFO & Prefetch & Total\\
\midrule
NOPREF & 18,764 & 18,489 & 0 & 37,253\\
IPCP (L1D) & 520 & 18,489 & 18,246 & 37,255\\
Berti (L1D) & 300 & 18,489 & 18,466 & 37,255\\
Pythia/Scooby (L2C) & 18,764 & 18,489 & 0 & 37,253\\
\bottomrule
\end{tabular}
\end{table}

\subsection{Similar IPC, dissimilar prefetch activity}
\begin{table}[t]
\caption{L1D prefetch requests in matched IPCP and Berti runs. Reduction is Berti relative to IPCP.}
\label{tab:requests}
\centering\footnotesize
\begin{tabular}{lrrr}
\toprule
Kernel & IPCP & Berti & Reduction\\
\midrule
FFT &1,978,333&11,079&99.44\%\\
Convolution &1,655,165&18,480&98.88\%\\
MatMul &4,425,774&1,765,617&60.11\%\\
\bottomrule
\end{tabular}
\end{table}

Across all three kernels, Berti generates fewer L1D prefetch \emph{requests} than IPCP (Table~\ref{tab:requests}); request counts are not issuance or distinct-line counts. On convolution, the two treatments have near-equal IPC gains despite a 98.88\% request reduction. For MatMul, IPCP reaches 0.99799 IPC and Berti reaches 0.99678 IPC, a relative gap of approximately 0.12\%; Berti nevertheless generates 60.11\% fewer L1D prefetch requests. Table~\ref{tab:matmul} details the recorded activity.

\begin{table}[t]
\caption{Recorded MatMul L1D activity (50M-instruction ROI). $U/F$ is useful fills divided by fills, not measured off-chip savings.}
\label{tab:matmul}
\centering\footnotesize
\begin{tabular}{lrr}
\toprule
Metric & IPCP (L1D) & Berti (L1D)\\
\midrule
IPC & 0.99799 & 0.99678\\
Requests &4,425,774&1,765,617\\
Issued &4,389,464&1,763,440\\
Fills &2,066,031&1,539,798\\
Useful &1,557,680&1,536,393\\
Useless &508,340&3,406\\
Useful / filled &75.39\%&99.78\%\\
\bottomrule
\end{tabular}
\end{table}

IPCP registers 2,066,031 fills, of which 1,557,680 are useful, versus Berti's 1,539,798 fills, of which 1,536,393 are useful. The useful-event counts differ by only about 1.37\% despite the much larger request-count difference. The reported useful-plus-useless totals fall short of fills by 11 events for IPCP and exceed fills by one for Berti. Source inspection confirms that filled, useful, and useless counters increment on different events (cache installation, tagged access, and eviction); the precise event-level source of these small ROI accounting differences is not fully established, so the three counts are not forced into an exhaustive partition. More importantly, neither requests nor useful fills alone measure off-chip DRAM requests, bytes transferred, energy, or all hardware costs. The comparison instead exposes a measurable \emph{performance--prefetch-activity trade-off} within a same-cache-level pair.

\section{Discussion and Threats to Validity}
\subsection{Architectural interpretation and ML implications}
The corpus and pilot provide complementary forms of evidence. FFT's high source-address same-line fraction (70.72\%) accompanies modest tested L1D prefetch IPC gains, whereas MatMul's lower same-line fraction (55.61\%) accompanies approximately 47\% gains for the L1D treatments. This cross-measure contrast shows that $S_{64}$ alone cannot serve as a validated selector. The IPCP--Berti comparison further shows that IPC gain alone can conceal large changes in request volume. These results invite a future study of workload signatures combining locality, where latency is exposed in the hierarchy, and the amount of prefetch activity associated with the benefit.

\subsection{Threats to validity}
\textbf{Platform, workload, and provenance:} Our modeled hierarchy is not a calibrated embedded SoC, and standalone synthetic DSP kernels are not full ML inference. The three simulation-complete workloads have documented optimization-disabled MSVC builds; their source-address streams may contain additional stack and loop activity compared with optimized ML libraries. Compiler provenance for the remaining corpus and complete source-to-trace lineage remain incomplete.\par
\noindent\textbf{Memory-hierarchy coverage:} One 1,024-point complex-double FFT array occupies 16 KiB; the three 128$\times$128 double MatMul arrays occupy 384 KiB; one 256$\times$256 double convolution input occupies 512 KiB and its 254$\times$254 output approximately 504 KiB. These are source-level array footprints, not cache occupancy. Although MatMul has high L1D load MPKI and very few L2C misses in this model, we do not infer guaranteed LLC residency, zero DRAM activity, or energy savings.

\textbf{Coverage and uncertainty:} Only three selected kernels have complete matched prefetcher results. The MFCC baseline deadlocked before finishing warm-up; the three remaining MFCC arms were not attempted and no replacement measurement was substituted. Every completed treatment was a single attempt, and the four sampled characterization windows are positions in one trace rather than independent input replicates. There are no empirical between-input confidence intervals or claims of statistical significance.

\textbf{Treatment and measurement semantics:} IPCP and Berti operate at L1D, while Pythia/Scooby runs at L2C with LLC-directed fills. The released logs confirm a featurewise SARSA configuration with training activity; the chosen L2C placement and LLC-directed fills are not a same-level mechanism comparison. Address slots are not timed cache accesses. Requests, issues, fills, useful events, demand misses, off-chip transfers, and energy are distinct quantities.

\subsection{Research path}
A larger matched study should verify exact source and binary provenance, evaluate more input instances and DSP kernels, compare externally with suites such as SPEC CPU2017, and isolate prefetcher placement through same-level controls. Separate model- or device-level measurements would be required for end-to-end acceleration and energy claims. A runtime workload-aware prefetcher selector remains an open design hypothesis, not an implemented contribution of the present paper.

\section{Conclusion}
We characterized 13 DSP traces containing 1,274,683,876 instruction records and measured 12 matched prefetching arms on FFT, convolution, and matrix multiplication. Locality, hotspot dominance, and footprint vary across kernels, while their prefetcher responses are also distinct. Most notably, IPCP and Berti deliver approximately 47\% higher MatMul IPC than NOPREF, but Berti generates 60.11\% fewer L1D prefetch requests for nearly identical IPC. Adjacent same-line locality alone does not predict this response: FFT has 70.72\% locality and relatively modest L1D gains, whereas MatMul has 55.61\% locality and substantially larger gains. The remaining research question is: \emph{what low-overhead runtime signature can identify when prefetching is beneficial, where to place it, and whether its expected benefit justifies the requests it generates?}


\begin{thebibliography}{19}
\bibitem{mlperf} V. J. Reddi \emph{et al.}, ``MLPerf Inference Benchmark,'' in \emph{Proc. 47th ACM/IEEE Int. Symp. Computer Architecture (ISCA)}, 2020, doi: 10.1109/ISCA45697.2020.00045.
\bibitem{mlperftiny} C. Banbury \emph{et al.}, ``MLPerf Tiny Benchmark,'' in \emph{Advances in Neural Information Processing Systems}, Datasets and Benchmarks Track, 2021.
\bibitem{eyeriss} Y.-H. Chen, J. S. Emer, and V. Sze, ``Eyeriss: A Spatial Architecture for Energy-Efficient Dataflow for Convolutional Neural Networks,'' in \emph{Proc. 43rd ACM/IEEE Int. Symp. Computer Architecture (ISCA)}, 2016.
\bibitem{ipcp} S. Pakalapati and B. Panda, ``Bouquet of Instruction Pointers: Instruction Pointer Classifier-Based Spatial Hardware Prefetching,'' in \emph{Proc. 47th ACM/IEEE Int. Symp. Computer Architecture (ISCA)}, 2020, doi: 10.1109/ISCA45697.2020.00021.
\bibitem{berti} A. Navarro-Torres \emph{et al.}, ``Berti: An Accurate Local-Delta Data Prefetcher,'' in \emph{Proc. IEEE/ACM Int. Symp. Microarchitecture (MICRO)}, 2022, doi: 10.1109/MICRO56248.2022.00072.
\bibitem{pythia} R. Bera \emph{et al.}, ``Pythia: A Customizable Hardware Prefetching Framework Using Online Reinforcement Learning,'' in \emph{Proc. 54th IEEE/ACM Int. Symp. Microarchitecture (MICRO)}, 2021, doi: 10.1145/3466752.3480114.
\bibitem{tango} A. Karki \emph{et al.}, ``Tango: A Deep Neural Network Benchmark Suite for Various Accelerators,'' in \emph{Proc. IEEE Int. Symp. Performance Analysis of Systems and Software (ISPASS)}, 2019, doi: 10.1109/ISPASS.2019.00021.
\bibitem{deepbench} Baidu Research, ``DeepBench: Benchmarking Deep Learning Operations on Different Hardware,'' software benchmark suite. [Online]. Available: \url{https://github.com/baidu-research/DeepBench}.
\bibitem{rodinia} S. Che \emph{et al.}, ``Rodinia: A Benchmark Suite for Heterogeneous Computing,'' in \emph{Proc. IEEE Int. Symp. Workload Characterization (IISWC)}, 2009, doi: 10.1109/IISWC.2009.5306797.
\bibitem{athena} R. Bera, Z. Lang, C. Hengartner, K. Kanellopoulos, R. Kumar, M. Sadrosadati, and O. Mutlu, ``Athena: Synergizing Data Prefetching and Off-Chip Prediction via Online Reinforcement Learning,'' in \emph{Proc. IEEE Int. Symp. High-Performance Computer Architecture (HPCA)}, 2026, doi: 10.1109/HPCA68181.2026.11408449.
\bibitem{champsim} N. Gober \emph{et al.}, ``The Championship Simulator: Architectural Simulation for Education and Competition,'' arXiv:2210.14324, 2022.
\bibitem{micromama} C. Block, G. Gerogiannis, and J. Torrellas, ``Micro-MAMA: Multi-Agent Reinforcement Learning for Multicore Prefetching,'' in \emph{Proc. 58th IEEE/ACM Int. Symp. Microarchitecture (MICRO)}, 2025, pp. 884--898, doi: 10.1145/3725843.3756096.
\bibitem{mibench} M. R. Guthaus \emph{et al.}, ``MiBench: A Free, Commercially Representative Embedded Benchmark Suite,'' in \emph{Proc. IEEE Int. Workshop Workload Characterization (WWC)}, 2001, pp. 3--14, doi: 10.1109/WWC.2001.990739.
\bibitem{beebs} J. Pallister, S. Hollis, and J. Bennett, ``BEEBS: Open Benchmarks for Energy Measurements on Embedded Platforms,'' arXiv:1308.5174, 2013.
\bibitem{specchar} A. Limaye and T. Adegbija, ``A Workload Characterization of the SPEC CPU2017 Benchmark Suite,'' in \emph{Proc. IEEE Int. Symp. Performance Analysis of Systems and Software (ISPASS)}, 2018, pp. 149--158, doi: 10.1109/ISPASS.2018.00028.
\bibitem{simpoint} T. Sherwood, E. Perelman, G. Hamerly, and B. Calder, ``Automatically Characterizing Large Scale Program Behavior,'' in \emph{Proc. 10th Int. Conf. Architectural Support for Programming Languages and Operating Systems (ASPLOS)}, 2002, pp. 45--57, doi: 10.1145/605397.605403.
\bibitem{specmem} Q. Zou, Y. Zhu, Y. Tan, Y. Deng, and W. Chen, ``Temporal Characterization of Memory Access Behaviors in SPEC CPU2017 Workloads: Analysis and Synthesis,'' \emph{Future Generation Computer Systems}, vol. 130, pp. 33--45, 2022, doi: 10.1016/j.future.2021.12.009.
\bibitem{cmsisnn} L. Lai, N. Suda, and V. Chandra, ``CMSIS-NN: Efficient Neural Network Kernels for Arm Cortex-M CPUs,'' arXiv:1801.06601, 2018.
\bibitem{mcunet} J. Lin, W.-M. Chen, Y. Lin, J. Cohn, C. Gan, and S. Han, ``MCUNet: Tiny Deep Learning on IoT Devices,'' in \emph{Advances in Neural Information Processing Systems (NeurIPS)}, vol. 33, 2020.
\end{thebibliography}
\end{document}